\documentclass[a4paper,runningheads,envcountsame]{llncs}

\usepackage{amsmath,amssymb}
\usepackage{graphicx}
\usepackage[dvipsnames]{xcolor}
\usepackage{xspace}
\usepackage{tikz}
\usetikzlibrary{arrows.meta}
\usepackage[hidelinks,bookmarksdepth=2]{hyperref}

\makeatletter
\AddToHook{cmd/appendix/after}{%
  \def\Hy@chapterstring{section}%
}

\let\submission@paragraph\paragraph
\renewcommand{\paragraph}{\@ifstar\submission@starparagraph\submission@paragraph}
\ExplSyntaxOn
\newcommand{\submission@starparagraph}[1]{
  \par\noindent\textbf{#1}
  \regex_match:nnF { \. \Z } {#1} {.}
  \xspace
}
\ExplSyntaxOff
\makeatother

\AddToHook{env/proof/end}{\qed}

\newcommand{\Nat}{\mathbb{N}}
\newcommand{\NatPos}{\mathbb{N}_{+}}
\newcommand{\Int}{\mathbb{Z}}

\newcommand{\len}[1]{\lvert#1\rvert}

\newcommand{\PA}{\textsf{PA}\xspace}
\newcommand{\PAD}{\textsf{PAD}\xspace}
\newcommand{\EPAD}{\textsf{EPAD}\xspace}
\newcommand{\EPADScale}[1]{\ensuremath{\mathsf{EPADS}(#1)}\xspace}

\newcommand{\scaleU}{\mathsf{Scale}_U}

\title{Satisfiability of Word Equations with Length Constraints Is Undecidable}

\author{Sankalp Gambhir}
\institute{EPFL}

\begin{document}
\maketitle

\begin{abstract}
We prove that satisfiability of a finite conjunction of word equations and
length equalities is undecidable over the binary alphabet, with variables
ranging over possibly empty words.
We reduce from Diophantine satisfiability through existential Presburger
arithmetic with divisibility extended with a binary \emph{scale} predicate.
We realize such a predicate with word equations and length equalities by
encoding the lengths of words generated by repeatedly traversing a cycle in a
Nielsen graph backwards.
We implement the computable reduction and verify its satisfiability-preservation
property in the Lean 4 proof assistant.
\end{abstract}

\section{Introduction}
\label{sec:intro}
A \emph{word equation} \(L = R\) equates two concatenations of letters and
variables. A solution assigns a possibly empty word to each variable so that the
two sides evaluate to the same word. A length equality \(\len{L}=\len{R}\)
requires the two evaluated words to have the same length.

Verification and security analysis of string-manipulating programs often involve
such constraints on both string values and their
lengths~\cite{LinBarcelo2016,ReynoldsEtAl2017}. These applications have
motivated a broad literature on practical string solving, surveyed by
Amadini~\cite{Amadini2023}. Within satisfiability modulo theories (SMT),
dedicated string procedures combine reasoning about word equations and regular
language membership with arithmetic on
lengths~\cite{LiangEtAl2014,BerzishEtAl2017,BarbosaEtAl2022,HagueEtAl2025}.
These procedures are sound but incomplete for the general problem, so some
queries can remain unresolved~\cite{LinMajumdar2021,PrzybockiBarrett2026}.

Word equations and their extensions have been studied in computer science and
mathematics for decades, partly due to their close relation to arithmetic
theories. Quine showed how to interpret natural-number arithmetic in the
first-order theory of concatenation~\cite{Quine1946}. Markov pursued the
connection through satisfiability. Since systems of word equations could be
translated into Diophantine equations, proving their satisfiability problem
undecidable would have given a negative answer to Hilbert's tenth problem. In
1968, Matiyasevich gave a translation to Diophantine equations for his systems
with word equations, length equalities, and length divisibility
conditions~\cite{Matiyasevich1968}.

Makanin's seminal work gave a decision procedure for satisfiability of word
equations~\cite{Makanin1977}. Je\.z later gave a nondeterministic linear-space
algorithm~\cite{Jez2017}. For word equations with linear length constraints,
decidability remained open~\cite{PrzybockiBarrett2026}.

We prove that satisfiability is undecidable for finite conjunctions of word
equations and length equalities over the fixed alphabet \(\{0,1\}\), with
variables ranging over possibly empty words
(\autoref{thm:reduction-undecidability}). Undecidability already holds for a
single word equation with a conjunction of length equalities
(\autoref{cor:single-word-equation}).


We reduce from Diophantine satisfiability through an extension of
\emph{existential Presburger arithmetic with divisibility} (\EPAD). In
\EPAD, we ask whether natural-number values can satisfy constraints on
additive expressions, including divisibility tests such as \(x+1\mid 2y\).
This satisfiability problem is decidable~\cite{Beltiukov1976,Lipshitz1978},
with an \(\mathsf{NEXP}\) upper bound due to Lechner, Ouaknine, and
Worrell~\cite{LechnerOuaknineWorrell2015}.


Fix a set \(U\) of positive integers. We write \EPADScale{U} for \EPAD
extended with a binary \emph{scale predicate} \(\scaleU(g,n)\). It holds
when \(g>0\) and \(n=gu\) for some \(u\in U\). Thus it tests divisibility
with the quotient restricted to \(U\). We use unbounded sets \(U\) whose
successive elements at least double (\autoref{subsec:prelim-scale}).

The arithmetic reduction chooses a bound \(B\) above all values needed to
evaluate the input polynomials. Unboundedness lets us choose \(B\) in \(U\), and
scale conditions allow us to encode a large modulus \(D\) and a cutoff
below which multiplication can be expressed by ordinary divisibility
(\autoref{sec:epad}).


For the scale construction, we use Lin and Majumdar's counter-system view of
Nielsen transformations~\cite{LinMajumdar2021}. A control state records
the order of variable occurrences, and the counters form the \emph{length
profile}. A \emph{return} is a path whose endpoints have the same order.
Repeatedly reversing a suitable cycle in the order graph from a fixed final
profile gives starting profiles whose totals at least double. This is the
candidate set \(U\) for a scale.

We use word equations and length equalities to test whether a prescribed final
profile is reachable from a given starting profile by a return. A single test
can admit profiles that reach the same endpoint along unintended paths, adding
totals that violate the intended gap condition.
We show that a family of \emph{linked tests} can eliminate unintended cycles to
encode reachability for a selected orbit. The length totals of accepted profiles
form the set \(U\). Since the length updates are linear, multiplying the
prescribed final profile by a positive integer \(g\) multiplies the accepted
totals by \(g\). The resulting constraints express membership in \(gU\)
(\autoref{sec:scale}).

In \autoref{sec:reduction}, we use the scale encoding to translate positive
conjunctive \EPADScale{U} instances into word equations and length equalities.

\paragraph*{Formalization and code}
We formalize the reduction in the Lean 4 proof assistant. The computable
reduction \nolinkurl{reduceIntegersToConjunction} translates an integer
polynomial into word equations and length equalities. The theorem
\nolinkurl{reduce_integers_to_conjunction_correct} proves that the output
conjunction is satisfiable exactly when the polynomial has an integer zero.
The formalization depends only on Lean's standard library, and the proof is
verified by the Lean kernel with no non-standard axioms. We also implement the
witness search and certification in Scala (\autoref{sec:search}).
Both developments are available open source at:
\begin{center}
  \url{https://doi.org/10.5281/zenodo.24983990}
\end{center}

\paragraph*{Related work.}
By accelerating these counter systems, Lin and Majumdar obtain decidability for
regular-oriented word equations with length
constraints~\cite[Theorem~5.4]{LinMajumdar2021}. They also give a quadratic word
equation whose \emph{length abstraction}, the set of length vectors of its
solutions, is not Presburger-definable~\cite[Theorem~3.5]{LinMajumdar2021}. Day
and Konefal use matrix reachability to prove decidability with length
constraints for quadratic word equations in at most two unknowns. They also show
that every \EPAD-definable relation can be built from length abstractions of
word equations~\cite{DayKonefal2026}. Barros, Cadilhac, and P\'erez use this
connection to prove \(\mathsf{NEXP}\)-hardness of satisfiability for positive
Boolean combinations of word equations and quantifier-free Presburger length
constraints over a fixed binary alphabet, with variables ranging over nonempty
words~\cite[Corollary~1.2]{BarrosCadilhacPerez2026}.
In our construction, the Nielsen transformations of a quadratic word equation
supply the return tests. A word equation expressing one of these tests can
contain more than two occurrences of a variable.

\section{Preliminaries}
\label{sec:prelim}

\subsection{Word equations and length equalities}

Fix \(\Sigma=\{0,1\}\) and a countably infinite set of word variables
\(\mathcal X\) disjoint from \(\Sigma\). A word term is an element of
\((\Sigma\cup\mathcal X)^*\). An assignment \(\rho:\mathcal X\to\Sigma^*\)
extends to word terms by fixing the letters and preserving concatenation.
Variables may take the empty word \(\varepsilon\), whose length is zero.
Lengths add under concatenation.

For a word \(v\) and a nonnegative integer \(k\), write \(v^k\) for the
concatenation of \(k\) copies of \(v\), with \(v^0=\varepsilon\). A nonempty
word \(w\) is \emph{primitive} if \(\not\exists\ k \in \Nat, v \in \Sigma^*.\ k >
1 \land w = v^k\), i.e., if there is no way to split it into two or more
identical blocks.

For word terms \(L,R\), the atoms are the word equation \(L=R\) and the
length equality \(\len{L}=\len{R}\). The former holds under \(\rho\)
when \(\rho(L)=\rho(R)\), and the latter when
\(\len{\rho(L)}=\len{\rho(R)}\). The target problem asks whether a finite
conjunction of these atoms is satisfiable by an assignment of binary words.

\subsection{Presburger arithmetic and divisibility}

Write \(\Nat=\{0,1,2,\ldots\}\) and \(\NatPos=\Nat\setminus\{0\}\).
\emph{Presburger arithmetic} (\PA) is the first-order theory of
\((\Nat;0,1,+,\leq)\). Its terms are built using variables, \(0\), \(1\), and
addition. We write them in additive form \(c+\sum_i a_i x_i\) with
\(c,a_i\in\Nat\), where the coefficients denote repeated addition. The atoms are
\(s=t\) and \(s\leq t\) for additive terms \(s,t\). We write \(s<t\) for
\(s+1\leq t\), and reverse the arguments for \(>\) and \(\geq\). Presburger
arithmetic admits quantifier elimination after adding divisibility predicates
\(k\mid\cdot\) for each fixed \(k\geq 1\)~\cite{Presburger1991,Cooper1972}.

\emph{Presburger arithmetic with divisibility} (\PAD) is the first-order
theory of the structure \((\Nat;0,1,+,\leq,\cdot\mid\cdot)\). Its additional atoms are
\(s\mid t\) for additive terms \(s,t\). For values \(a,b\in\Nat\), \(a\mid b\)
holds when \(b=ka\) for some \(k\in\Nat\). Both arguments can contain variables,
as in \(x+1\mid 2y\).

\emph{Existential Presburger arithmetic with divisibility} (\EPAD) consists
of sentences of the form
\begin{gather*}
  \exists x_1\cdots\exists x_n\,\theta,
\end{gather*}
where \(\theta\) is quantifier-free in the language of \PAD and the prefix binds
all its variables. This sentence is true in the above structure exactly when
\(\theta\) is satisfiable, meaning that some assignment of natural numbers
to its variables makes it true. Thus satisfiability of quantifier-free \PAD
formulas and truth of \EPAD sentences are equivalent decision problems.
They are decidable~\cite{Beltiukov1976,Lipshitz1978}. Truth of \PAD
sentences with unrestricted quantifiers is undecidable because multiplication
is first-order definable from successor and divisibility~\cite{Robinson1949}.

In an arithmetic instance \emph{with positive divisors}, every divisibility atom
\(s\mid t\) comes with a conjunct \(0<s\). The reductions use this fragment and
leave these conjuncts implicit when listing constraints.

\subsection{Existential arithmetic with a scale predicate}\label{subsec:prelim-scale}

Fix any \(U\subseteq\NatPos\). For values \(g,n\in\Nat\), the binary predicate
\(\scaleU(g,n)\) holds when \(g>0\) and \(n=gu\) for some \(u\in U\). Write
\(gU=\{gu:u\in U\}\).

For a fixed finite \(U\), the scale predicate is expressible in Presburger
arithmetic by the formula
\begin{gather*}
  g>0 \ \land\ \bigvee_{u\in U}(n=ug).
\end{gather*}
Each \(u\) in the disjunction is a fixed coefficient, so \(ug\) is an
additive term. Substituting this formula for each scale atom gives an
equivalent \EPAD sentence. Satisfiability is therefore decidable for
finite \(U\).

The reduction uses unbounded sets \(U\subseteq\NatPos\) satisfying the
\emph{doubling condition}
\begin{gather*}
  \forall u,v\in U,\qquad u<v \ \Longrightarrow\ v\geq 2u.
\end{gather*}
Equivalently, each successive element is at least twice the preceding one
when \(U\) is listed in increasing order. The set of powers of two is
unbounded and satisfies this condition. For this choice of \(U\),
\(\scaleU(3,n)\) holds for \(n=3,6,12,24,\ldots\).

For any fixed \(U\subseteq\NatPos\), we denote the existential theory of
\((\Nat;0,1,+,\leq,\cdot\mid\cdot,\scaleU)\) by \(\EPADScale{U}\). It uses the
same additive terms as \EPAD and adds the atomic formulas \(\scaleU(s,t)\) for
additive terms \(s,t\). Under an assignment, the atom tests the values of those
two terms using the fixed interpretation of \(\scaleU\).

The \emph{positive conjunctive satisfiability problem} for \EPADScale{U} takes
as input a sentence of the form
\begin{gather*}
  \exists x_1\cdots\exists x_n\,\bigwedge_{i=1}^m \phi_i,
\end{gather*}
where the prefix binds every variable in the conjunction and each \(\phi_i\)
is an equality, order comparison, divisibility atom, or scale atom. The
question is whether some tuple of natural numbers makes all conjuncts true.
The set \(U\) is fixed in the structure used to evaluate the sentence.

\subsection{Diophantine equations}\label{subsec:prelim-diophantine}

A Diophantine instance over the integers is an equation \(P=0\) with
\(P\in\Int[x_1,\ldots,x_n]\). The problem asks
whether \(P\) has a zero in \(\Int^n\). This problem is undecidable by the
Davis--Putnam--Robinson--Matiyasevich theorem~\cite{Matiyasevich1971}.

An equivalent formulation asks whether \(P_+=P_-\) has a solution in \(\Nat^m\),
where \(P_+\) and \(P_-\) are polynomials in
\(\Nat[y_1,\ldots,y_m]\)~\cite{LarcheyWendlingForster2022}. From an
integer instance, substitute \(x_i^+-x_i^-\) for each \(x_i\), using fresh
natural-number variables~\cite{Matiyasevich1971}. Expand and move the
terms with negative coefficients to the right-hand side. Every integer is a
difference of two natural numbers, so this translation preserves
satisfiability in both directions. For example, \(xy-1=0\) becomes
\begin{gather*}
  x^+y^++x^-y^- = x^+y^-+x^-y^++1.
\end{gather*}

To translate a natural-number instance into an integer instance, replace each
natural variable by a sum of four squares of fresh integer variables. By
Lagrange's four-square theorem, these sums range over exactly
\(\Nat\)~\cite[\S~9]{LarcheyWendlingForster2022}.

In the formalization, \nolinkurl{SignedPolynomial.split} constructs the two
natural polynomials. The theorem \nolinkurl{equation_correct} in the same
namespace proves equisatisfiability.

\section{Undecidability with a scale predicate}
\label{sec:epad}
Fix an unbounded set \(U\subseteq\NatPos\) satisfying the doubling condition
from \autoref{subsec:prelim-scale}. Given a Diophantine equality \(P_+=P_-\)
in the natural-number formulation of \autoref{subsec:prelim-diophantine},
we construct a positive conjunctive \EPADScale{U} instance with positive
divisors that is satisfiable exactly when the equality is.

We encode the evaluation of the two input polynomials one operation at a time
and require their results to agree. Constants, sums, and the equality of the two
results use only additive terms and are therefore already in the target language.
The main step is to express a multiplication constraint \(z=xy\) in the target
language.

Since each evaluation uses finitely many values and \(U\) is unbounded, we can
require all those values to lie below a common bound \(B\in U\), chosen
existentially. With this bound and a sufficiently large modulus \(D\), a
divisibility test can check whether \(z-xy=0\), provided we have a variable for
\(Dy\). To force that variable to equal \(Dy\), we restrict it to multiples of
\(D\) below \(H=DB\) and use a second divisibility test to select the quotient
\(y\). Two scale atoms finally enforce the cutoff equality \(H=DB\).

\subsection{From a polynomial to multiplication constraints}

Write each side of \(P_+=P_-\) as an expression built from constants and
variables using addition and multiplication.
Use the original variables for the inputs and a fresh variable for each
constant or operation result. A constant adds a constraint \(x=c\), an
addition adds \(z=x+y\), and a multiplication adds \(z=xy\). Let \(r_+\) and
\(r_-\) be the variables for the full expressions \(P_+\) and \(P_-\), and add
the constraint \(r_+=r_-\).

A solution of \(P_+=P_-\) extends to the new variables by giving each one the
value of its subexpression. Conversely, in any solution of the constraints,
each calculation gives the correct value once its operands have been
evaluated. Following the calculations from the original variables to
\(r_+\) and \(r_-\) therefore recovers the values of \(P_+\) and \(P_-\).
The final equality \(r_+=r_-\) ensures these values agree.
(Lean: \nolinkurl{Equation.lower_correct})

\subsection{Checking a product below the bound}\label{sec:epad-product}

For a multiplication constraint \(z=xy\), introduce a fresh variable \(p_y\)
to stand for \(Dy\) and use the divisibility atom
\begin{gather}
  D+x\mid p_y+z. \label{eqn:py-atom}
\end{gather}
Take an assignment whose values satisfy \(B\geq 2\), \(x,y,z<B\),
\(D\geq B(B+1)\), and \(p_y=Dy\). The following identity uses the assigned
values and takes the difference \(z-xy\) over the integers.
\begin{gather*}
  p_y + z \ =\ Dy + z \ =\ (D + x)y + (z - xy).
\end{gather*}
Thus \(p_y + z\) is congruent to \(z - xy\) modulo \(D + x\). The bounds give
\(z<D\) and \(xy<B^2\leq D\), so \(|z - xy| < D \leq D + x\). Since the
only multiple of \(D + x\) in that range is zero, \(D + x \mid p_y + z\) implies
\(z = xy\). Conversely, if \(z=xy\), the dividend is \((D+x)y\).
(Lean: \nolinkurl{product_test})

For example, with \(B = 8\), \(D = 72\), \(x = 2\), and \(y = 3\), the atom
\eqref{eqn:py-atom} becomes \(74 \mid 216 + z\). As \(z\) ranges from \(0\)
to \(7\), the only multiple of \(74\) reached by \(216 + z\) is \(222\), at
\(z = 6\).

It remains to force \(p_y=Dy\). We use a single cutoff variable \(H\) for
the whole instance. For each distinct right operand \(y\), add the atoms
\begin{gather*}
  p_y<H,\qquad D\mid p_y,\qquad D+1\mid p_y+y.
\end{gather*}
Suppose the shared constraints give \(H=DB\) and \(D\geq B(B+1)\), and
the assignment has \(y<B\). The first two atoms give \(p_y=Dk\) for some
\(0\leq k<B\). Modulo \(D+1\), the value of \(p_y+y\) is congruent to
\(y-k\). The third atom therefore forces \(k=y\), since
\(\lvert y-k\rvert<B<D+1\). Conversely, setting \(p_y=Dy\) satisfies
all three atoms. One auxiliary \(p_y\) serves every multiplication with
right operand \(y\).
(Lean: \texttt{Attachment.\{sound, complete\}})

The use of a second divisibility to pin down a bounded quotient also appears
in Barros, Cadilhac, and P\'erez's product construction. They choose a
power-of-two multiplier from bounds on a factor and the
product~\cite[Lemmas~4.6 and~4.7]{BarrosCadilhacPerez2026}. Here \(D\) is a
shared modulus chosen existentially to work for all the products in the input.

\subsection{Choosing the shared bound and modulus}\label{sec:epad-bound}

The product test requires \(B \geq 2\), \(D \geq B(B + 1)\), and \(H = DB\). We
can choose a large \(D\) by taking a positive common multiple of \(B\) and \(B +
1\), since these integers are coprime. To obtain \(H\), observe that at the
desired value \(H = DB\), both \(H/D\) and \((H + B)/(D + 1)\) equal \(B\). We
use two scale atoms to require that both quotients lie in \(U\). The full
constraints on \(B, D, H\) are
\begin{gather*}
  B\geq 2,\qquad B\mid D,\qquad B+1\mid D,\\
  \scaleU(D,H),\qquad \scaleU(D+1,H+B).
\end{gather*}

Take a satisfying assignment to these atoms. The first scale atom gives
\(D > 0\), so the two ordinary divisibilities give
\(D \geq B(B + 1) > B\). The scale atoms also give \(u, v \in U\) with \(H =
Du\) and \(H + B = (D + 1)v\). Subtracting the first equality from the second
over the integers gives
\begin{gather*}
  B=v+D(v-u).
\end{gather*}
If \(v > u\), the right-hand side exceeds \(D\) and hence exceeds \(B\). If \(u
> v\), the gap assumption on \(U\) gives \(u \geq 2v\), so the right-hand side
is at most \(v - Dv \leq 0\). Both cases are impossible. Thus \(u = v\), which
gives \(B = u = v \in U\) and \(H = DB\). Conversely, every \(B \in U\) with \(B
\geq 2\) can be used in these constraints by choosing \(D = B(B + 1)\) and \(H =
DB\).
(Lean: \texttt{Calibration.\{sound, complete\}})

When \(U\) is the set of powers of a fixed prime \(p\), \(\scaleU\) is
\(p\)-divisibility on positive integers. For this choice of \(U\) and
\(B\in U\), the two scale atoms are the first two tests in Pheidas's
criterion for \(H=DB\), which also tests \(p\)-divisibility of \(H+pB\) by
\(D+p\)~\cite{Pheidas1987,Gitin2022}. Our lower bound on \(D\)
lets us use the gap in \(U\) to force the two quotients to agree.

For any fixed \(\delta>0\), the construction also works for an unbounded \(U\)
whose successive elements grow by a factor of at least \(1+\delta\). It suffices
to add \(D\geq\lceil 1/\delta\rceil\) to the shared constraints. We use the
doubling condition because the concrete scale we construct satisfies it.

\subsection{The output instance}

\begin{theorem}\label{thm:epad-scale} There is a computable translation from
  natural-number Diophantine equations to positive conjunctive \EPADScale{U}
  instances with positive divisors and exactly two scale atoms. For every
  unbounded \(U\subseteq\NatPos\) satisfying the doubling condition, the output
  is satisfiable as an \EPADScale{U} instance exactly when the input equation is
  satisfiable.
\end{theorem}

\begin{proof}
Keep the constant assignments, additions, and output equality from the
polynomial evaluation. Add the shared constraints on \(B, D, H\) from
\autoref{sec:epad-bound} and a bound \(w < B\) for each variable \(w\) of the
polynomial evaluation. For each distinct right operand \(y\), add the three
constraints on \(p_y\) from \autoref{sec:epad-product}. Replace every
multiplication \(z = xy\) by \(D + x \mid p_y + z\). Include the
positive-divisor guards and existentially quantify all variables.

Given a solution of \(P_+=P_-\), evaluate both sides to obtain values for the
intermediate variables. Since \(U\) is unbounded, we can choose \(B\in U\) with
\(B\geq 2\) above every value in the evaluation. Set \(D=B(B+1)\), \(H=DB\), and
\(p_y=Dy\) for each right operand \(y\). These choices satisfy the shared
constraints and all the constraints for each multiplication. The guards hold
because every divisor is positive.

In the other direction, any solution of the output instance gives \(D \geq B(B +
1)\) and \(H = DB\), and the constraints on each \(p_y\) give \(p_y = Dy\). The
product atoms therefore recover all the original multiplications. The two
polynomials evaluate to the values of \(r_+\) and \(r_-\), which agree by the
retained output equality.

The shared constraints for \(B,D,H\) contain the only two scale atoms,
regardless of the number of multiplications. The translation is uniform in \(U\)
because the output syntax depends only on the input equation, with \(U\) used to
interpret the scale predicate.
\end{proof}

In the formalization, \nolinkurl{Equation.toEPADS_correct} proves this theorem
for the computable reduction \nolinkurl{toEPADS}.

\section{Representing scale constraints}
\label{sec:scale}
To transfer the arithmetic reduction to words, we represent each natural number
by the length of a binary word. The reduction in \autoref{thm:epad-scale} works
for any unbounded set \(U \subseteq \NatPos\) whose successive elements at least
double. We can therefore choose \(U\) to fit the word construction.

The goal is to find such a set \(U\) and a conjunction \(\Psi(G, N, \bar Z)\) of
word equations and length equalities. For every pair of words \(w,v\), we
require the following equivalence.
\begin{gather}
  \scaleU(\len{w},\len{v})\text{ holds}
  \quad\Longleftrightarrow\quad
  \exists \rho\ \bigl(\rho(G)=w\land \rho(N)=v\land \rho\models\Psi\bigr).
  \label{eqn:scale-equiv}
\end{gather}
The assignment chooses values for the auxiliary variables \(\bar Z\) with
\(G,N\) fixed. The equivalence holds for every choice of \(w,v\) of the
specified lengths. This lets us use the same word to represent an arithmetic
variable wherever it occurs, with fresh auxiliary words for each scale atom.

\subsection{Strict Nielsen cancellation}
\label{subsec:strict-nielsen}

Take a solution of \(AABC = CDDB\) in which the word for \(A\) is nonempty and
shorter than the word for \(C\). The equality enforces that the shorter word
must be a prefix of the longer one. Let \(C'\) name the suffix left over after
removing this prefix. Replace every instance of \(C\) by \(AC'\). Both sides now
begin with \(A\), so we can cancel that occurrence on each side.
\begin{gather*}
  A\,ABAC' = A\,C'DDB \quad\longmapsto\quad ABAC' = C'DDB.
\end{gather*}
We reuse the label \(C\) for the suffix \(C'\), so the resulting equation is
\(ABAC = CDDB\). For example, if the words for \(A,B,C,D\) had lengths
\((1,1,4,1)\), their lengths after the move are \((1,1,3,1)\).

This is the strict case of the standard Nielsen prefix
transformation~\cite[\S~3.1]{LinMajumdar2021}. Lin and Majumdar organize
Nielsen transformations of quadratic equations into a counter system whose
control state records the current equation and whose counters record the
variable lengths~\cite[\S~4]{LinMajumdar2021}.

Fix a finite set \(\mathcal A\) of variable labels. For the example above,
\(\mathcal A = \{A,B,C,D\}\). A \emph{row} is a finite sequence of labels
from \(\mathcal A\), such as \(AABC\). Write \(\#_a(L)\) for the number of
occurrences of \(a\) in a row \(L\), and write \(\operatorname{hd}(L)\) for the first label, or
\emph{head}, of a nonempty row. An \emph{order} is a pair
\(\mathcal P = (L,R)\) of nonempty rows satisfying
\begin{gather*}
  \#_a(L) + \#_a(R) = 2 \qquad (a \in \mathcal A),\\
  \operatorname{hd}(L) \ne \operatorname{hd}(R).
\end{gather*}
An order describes the variable occurrences on the two sides of the equation. A
\emph{length profile} is a vector \(x = (x_a)_{a \in \mathcal A}\) in
\(\NatPos^{\mathcal A}\). The entry \(x_a\) gives the length of the word
assigned to label \(a\) and is used at both occurrences of that label. A state
is a pair \((\mathcal P,x)\).

To track how the order changes under successive cancellations, we collect the
possible moves in a directed graph. In this \emph{order graph}, the vertices are
the orders on \(\mathcal A\). To compute an outgoing edge from \(\mathcal P =
(L,R)\), choose one of its heads as the \emph{winner} \(w\) and the other as the
\emph{donor} \(d\) of the move. The edge label \(wd\) lists them in that order.
Let \(\sigma_{w,d}\) be the substitution on rows that replaces every \(w\) by
\(dw\) and fixes all other labels. Both substituted rows start with \(d\), so
define the new rows \(L',R'\) by
\begin{gather*}
  \sigma_{w,d}(L) = dL',\qquad
  \sigma_{w,d}(R) = dR'.
\end{gather*}
Keep the edge \(\mathcal P \xrightarrow{wd} (L',R')\) if both \(L'\) and \(R'\)
are nonempty. The substitution inserts two copies of \(d\), one before each
occurrence of \(w\), and cancellation deletes two copies of \(d\). Thus every
label still occurs twice. The row that started with \(w\) still starts with
\(w\). In the row that started with \(d\), the deleted occurrence was its
original head, and each \(w\) is still preceded by its inserted \(d\). If this
second row is nonempty, its head therefore differs from \(w\). The target of
each retained edge is again an order. In the opening example, the edge is
labelled \(CA\) and goes from \((AABC, CDDB)\) to \((ABAC,CDDB)\).

For any positive profile \(x\) at \(\mathcal P\), a retained edge labelled
\(wd\) is enabled exactly when \(x_w>x_d\). Taking the edge gives the new
profile \(x'\) defined by
\begin{gather*}
  x'_w = x_w - x_d,\qquad x'_a = x_a \quad (a \in \mathcal A,\ a \ne w).
\end{gather*}
We call this a \emph{strict} move. The rule acts on orders and lengths. If
the profile comes from a solution, the two rows evaluate to the same word,
so the donor word is a prefix of the winner. Removing that prefix gives the
length update from the opening example.

\begin{figure}[htbp]
  \centering
  \begin{tikzpicture}[>=Stealth,
      order/.style={draw, rounded corners=2pt, inner sep=5pt},
      test/.style={font=\small, align=center}]
    \node[order] (p) {\texttt{AB=BA}};
    \draw[->] (p.155) to[out=158, in=202, looseness=6]
      node[test, left=2pt] {\(x_A > x_B\)\\ \(x_A \gets x_A - x_B\)} (p.205);
    \draw[->] (p.25) to[out=22, in=-22, looseness=6]
      node[test, right=2pt] {\(x_B > x_A\)\\ \(x_B \gets x_B - x_A\)} (p.335);
  \end{tikzpicture}
  \caption{The strict order graph of \(\texttt{AB=BA}\) showing length guards
    and transformations.}
  \label{fig:scale-two-loops}
\end{figure}
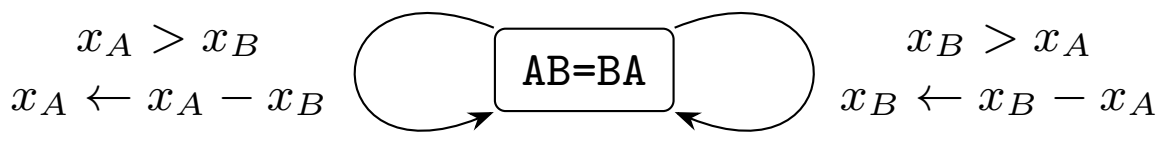

There are finitely many orders, each with \(2|\mathcal A|\) label occurrences.
A node can have two outgoing edges, as in \autoref{fig:scale-two-loops}, but
their guards are mutually exclusive. The head lengths determine the only
possible next move. The forward path stops if the lengths tie or if the edge for
the longer head was discarded because it would give an empty row.

Write \(S(x) = \sum_{a \in \mathcal A} x_a\) for the sum of the profile.
The length of row \(L\) under \(x\) is \(\ell_x(L) = \sum_{a \in \mathcal A}
\#_a(L)x_a\). In a move, \(x'_d + x'_w = x_w\), so replacing \(w\) by
\(dw\) preserves the evaluated length of each row before cancellation. Deleting
one initial \(d\) from each gives
\begin{gather*}
  \ell_{x'}(L') = \ell_x(L) - x_d,\qquad
  \ell_{x'}(R') = \ell_x(R) - x_d.
\end{gather*}
The difference of the two row lengths is therefore invariant. Each move
reduces \(S(x)\) by the positive integer \(x_d\), so every strict path is
finite.

\subsection{Generating lengths by reversing a lap}

We will generate starting lengths by undoing a fixed sequence of strict moves.
To describe the inverse, we first allow literal letters as well as variables,
as in \texttt{AB=aaB}. For a term \(W\) with \(c(W)\)
literal letters, its length under \(x\) is
\begin{gather*}
  \ell_x(W) = c(W) + \sum_{a \in \mathcal A} \#_a(W)x_a.
\end{gather*}
In a strict move, the guard is \(x_w>\ell_x(d)>0\). A literal letter has
length one, so the longer head \(w\) must be a variable. The donor \(d\) may
be a variable or a letter. Keep one coordinate per source variable, including
any variable that disappears from the rewritten equation. Let \(e_w\) denote
the coordinate vector at \(w\). The update and its inverse are
\begin{gather*}
  T_{w,d}(x) = x - \ell_x(d)e_w,\qquad
  T_{w,d}^{-1}(x') = x' + \ell_{x'}(d)e_w.
\end{gather*}
The move leaves the donor length unchanged, so the two maps are inverses.
For positive lengths \(x'\), the inverse restores
\(x_w=x'_w+\ell_{x'}(d)>\ell_x(d)>0\). Thus reversing the edge from a positive
profile gives a source profile at which the forward guard holds. Given words
solving the target equation, with values for any variables removed by the move,
the inverse on words prepends the donor to the winner.

If \(d\) is a literal letter, the update is the affine translation
\(x\mapsto x-e_w\). For example, in \(A0=0B\) with \(\len{A}>1\), write
\(A=0A'\) and cancel one leading zero from each side to get \(A'0=B\). If \(d\) is a
variable, the update is linear, with matrix \(I-e_we_d^\top\) and inverse
\(I+e_we_d^\top\).

On a fixed sequence of moves, keep the original coordinate set throughout.
If \(T_1,\ldots,T_m\) are the successive updates, the forward map is
\(T_m\circ\cdots\circ T_1\), and its inverse is
\(T_1^{-1}\circ\cdots\circ T_m^{-1}\). Composing affine maps with data
\((A_1,b_1)\) and \((A_2,b_2)\) gives the update
\(x\mapsto (A_2A_1)x+A_2b_1+b_2\). For a variable-only sequence, all the
translation terms are zero.

In the variable-only order graph, a \emph{lap} is a nonempty directed walk
from an order \(\mathcal P\) back to itself. Fix a lap with forward matrices
\(T_1,\ldots,T_m\) in traversal order. To reverse the lap, take its edges in
reverse order and undo their length updates. The resulting matrix is
\(M=T_1^{-1}\cdots T_m^{-1}\), acting rightmost first. Both \(M\) and \(M^{-1}\)
have integer entries. Reversing each edge from a positive profile restores its
forward guard. Thus for any positive profile \(z\), the lap can be taken
forward from \(Mz\) to \(z\).

From a positive integer seed profile \(t\), reversing the lap \(j\) times gives
\(M^jt\). If every column of \(M\) has sum at least two, then for every
nonnegative profile \(x\) we have
\begin{gather*}
  S(Mx)=\sum_{a\in\mathcal A}\Bigl(\sum_{b\in\mathcal A}M_{ba}\Bigr)x_a
  \geq 2S(x).
\end{gather*}
The successive totals therefore at least double. For any positive integer \(g\),
reversing the lap \(j\) times from \(gt\) gives \(M^j(gt)=gM^jt\) by linearity.
In the forward direction, this is a return to \(gt\) from a profile of total
\(gS(M^jt)\). Scaling the final lengths thus scales the starting total by
the same factor.

\subsection{Expressing a return for a fixed order}

Reversing a known lap generates starting lengths from prescribed final
lengths. We now want a formula that takes the starting lengths as input and
checks whether strict cancellations reach the prescribed final lengths at
the same order. Write \(\mathsf{R}_{\mathcal P}(\ell,\lambda)\) if \(\ell\) and
\(\lambda\) are positive integer profiles and a finite sequence of strict
forward moves takes \((\mathcal P,\ell)\) to \((\mathcal P,\lambda)\).
The intermediate orders may differ from \(\mathcal P\), and the sequence
may be empty.

Choose a terminal word of the prescribed length for each label. During a
return, each move removes a donor word from the front of both evaluated rows.
The formula uses a single auxiliary word \(P\) to hold all these donor words
in order. It requires each starting row to evaluate to \(P\) followed by the
terminal words for that row. These equations compare whole concatenations.
To recover the individual terminal pieces, we give each label a distinct
suffix tag and require its starting and terminal words to end in that tag.

\begin{lemma}[Tagged returns]\label{lem:scale-tagged-return} Fix an order
\(\mathcal P\) on \(k\) labels indexed by \(0,\ldots,k-1\), a positive integer
profile \(r=(r_0,\ldots,r_{k-1})\), and an integer \(K \geq 3k + 2\).
There is a conjunction
\(\Theta(G,H_0,\ldots,H_{k-1},\bar Z)\) of binary word equations and length
equalities such that, for every choice of binary words
\(w,v_0,\ldots,v_{k-1}\), the assignment \(G\mapsto w\), \(H_i\mapsto v_i\)
extends to a solution of \(\Theta\) if and only if \(g>0\) and
\(\mathsf{R}_{\mathcal P}(\ell,Kgr)\) both hold, where \(g=\len{w}\) and
\(\ell=(\len{v_i})_{i=0}^{k-1}\).
\end{lemma}

\begin{proof}
Write \(\mathcal P = (L_0,R_0)\). If
\((W_i)_{i=0}^{k-1}\) is a family of words, write \(W[L]\) for the concatenation
obtained by reading the labels of the row \(L\) and substituting their words
from \(W\). For auxiliary words \(Z,J,E\), impose
\begin{gather}
  Z0 = 0Z,\qquad J1 = 1J, \label{eqn:tagged-commutation}\\
  \len{Z} = \len{G},\qquad \len{J} = \len{G},\qquad \len{G} = \len{0E}.
  \label{eqn:tagged-run-lengths}
\end{gather}
The equality \(\len{G} = \len{0E}\) ensures \(g > 0\). By the classical
commutation theorem~\cite[Lemma~2.1]{DayEtAl2018}, \eqref{eqn:tagged-commutation}
forces \(Z\) to be a power of \(0\) and \(J\) a power of \(1\). Their lengths give
\(Z = 0^g\) and \(J = 1^g\).

\paragraph*{Encoding}
For each label \(i\), the tag \(\tau_i\) and terminal word \(T_i\) abbreviate
the following concatenation terms.
\begin{gather*}
  \tau_i = Z^k J Z^i J,\qquad
  T_i = Z^{Kr_i-i-2} J Z^i J.
\end{gather*}
The terminal word \(T_i\) has length \(Kgr_i\). Since \(r_i\geq 1\),
\(i<k\), and \(K\geq 3k+2\), its leading zero exponent \(Kr_i-i-2\)
is at least \(k\), so \(T_i\) ends in \(\tau_i\). All exponents in
these terms are fixed integers. With fresh auxiliary words \(P,X_i,Y_i\),
require
\begin{gather}
  X[L_0] = P\,T[L_0],\qquad X[R_0] = P\,T[R_0], \label{eqn:tagged-rows}\\
  X_i = Y_i\tau_i,\qquad \len{X_i} = \len{H_i}\qquad (0 \leq i < k).
  \label{eqn:tagged-input-lengths}
\end{gather}
The required \(\Theta\) is the conjunction of the constraints in
\eqref{eqn:tagged-commutation}, \eqref{eqn:tagged-run-lengths},
\eqref{eqn:tagged-rows}, and \eqref{eqn:tagged-input-lengths}. These constraints
use \(G,H_i\) only through their lengths. The auxiliary variables \(\bar Z\)
collect all the remaining variables.

\paragraph*{Identifying labels with tags}
Two overlapping tag occurrences in any word must have the same start and
label. To see this, note that \(0^{kg}1\) occurs exactly once within each
tag, at its start, because the internal run of zeros has length \(ig < kg\).
Suppose a second tag starts inside the first. If the first tag ends within
the opening \(kg\) zeros of the second, its last letter would have to be both
\(1\) and \(0\). Otherwise, the opening \(0^{kg}1\) of the second tag would
lie entirely inside the first, giving another occurrence of that pattern.
Thus tags starting at different positions are disjoint.

If two tags start at the same position, they agree through \(Z^kJ\). For labels
\(i < j\), the next \(ig\) letters are zeros in both tags, and the following
letter is \(1\) in \(\tau_i\) and \(0\) in \(\tau_j\). Hence two overlapping
occurrences are copies of the same tag at the same position.

\paragraph*{Correctness (\(\Rightarrow\))}
Take a solution of \(\Theta\). We seek a finite sequence of strict moves
from the order \((L_0,R_0)\) with words \(X_i\) to the same order with
words \(T_i\). We construct it by induction on the length of the remaining
prefix \(p\), starting at \(p=P\) and ending at \(p=\varepsilon\). For the
current order \((L,R)\) and words \(W_i\), the invariant is
\begin{gather*}
  W[L] = p\,T[L_0],\qquad W[R] = p\,T[R_0],\\
  W_i \text{ ends in } \tau_i \qquad (0 \leq i < k).
\end{gather*}
Initially \((L,R) = (L_0,R_0)\), \(W_i = X_i\), and \(p = P\).

If the current left row is \(L=i_1\cdots i_m\), its pieces are
\(W_{i_1},\ldots,W_{i_m}\) in that order. Put a \emph{cut} at the end of each
piece. The \(j\)th cut is at position \(\sum_{h=1}^j\len{W_{i_h}}\), so the
current order and the current words determine all the cut positions.
The equality \(W[L]=p\,T[L_0]\) lets us locate those same cuts relative to
the prefix \(p\) and the terminal words of the left row. Use \(W[R]=p\,T[R_0]\)
in the same way on the right. We count the cuts separately for each row,
including the cut at its end, so there are \(2k\) cuts in total.
A cut is past \(p\) when its position is greater than \(\len{p}\).

A cut past \(p\) ends just after a \(1\), the last letter of its tag.
This \(1\) is in the terminal part, where every \(1\) belongs to a
terminal suffix tag. The two tags overlap at that letter and hence
coincide. Thus the cut matches the end of a terminal word with the same
label. The cuts within each row have distinct positions. If all cuts
are past \(p\), the \(2k\) cuts therefore match all \(2k\) terminal ends,
and the matching labels give
\((L,R)=(L_0,R_0)\).

\emph{The empty-prefix case.}
If \(p=\varepsilon\), all cuts are past \(p\). Each piece then equals
its matched terminal word, giving \(W_i=T_i\) and completing the return.

\emph{A small cut when \(p\) is nonempty.}
Suppose both first cuts are past \(p\). Then all cuts are past \(p\), so
every terminal end is matched. For a head label \(i\), the first piece
is \(p\,T_i\). Its other occurrence comes later in a row, since the heads
are distinct, and spells \(T_i\). Both pieces are \(W_i\), forcing
\(p=\varepsilon\), a contradiction. Hence at least one first cut is at
or before \(\len{p}\).

\emph{Computing the next move.}
A head word of minimum length fits inside \(p\), the common prefix of
both evaluated rows. It is therefore a prefix of the other head word.
If the lengths tied, the two head words would be equal and their tags
would force the head labels to coincide, contradicting their distinctness.
Let \(d\) and \(w\) label the shorter and longer head words, respectively.

Apply the Nielsen cancellation of \autoref{subsec:strict-nielsen} to
obtain the next rows \(L',R'\) and words \(W'_i\). In the winner word,
the donor's tag ends at the point where we remove \(W_d\). The winner's
tag ends later and is disjoint from the donor's tag, so it survives
the cancellation. All other words keep their tags.

The move deletes \(W_d\) from the start of both evaluated rows.
Deleting the same word from \(p\) gives a shorter prefix \(p'\).
The two terminal parts stay intact, so both rows remain nonempty
and the invariant holds with \(p'\). Induction on \(\len{p}\) gives a
finite continuation to the terminal state. Starting at \(p=P\) yields
the required return from \(\ell\) to \(Kgr\).

\paragraph*{Correctness (\(\Leftarrow\))}
Conversely, let \(g>0\) and take a strict return from \(\ell\) to \(Kgr\).
We construct a solution for the encoding \(\Theta\).
Choose \(Z=0^g\), \(J=1^g\), and \(E=0^{g-1}\). Start at the final profile
\(Kgr\) with \(W_i=T_i\) and \(p=\varepsilon\). Read the return backwards,
undoing each move by restoring the previous order and prepending the donor word
to the winner word. The restored rows then evaluate to the donor followed by the
respective current row, since the forward move had cancelled that donor from
both rows. Prepend the donor to \(p\) as well. This preserves the row equalities
and suffix tags, and it restores the previous length profile. Once we reach
\(\ell\), use the restored words as \(X_i\) and the accumulated prefix as \(P\).
Taking \(Y_i\) to be the part of \(X_i\) before its suffix tag completes the
solution.
\end{proof}

The Lean equivalence for the tagged equations with \(K=3k+2\) is
\nolinkurl{Nielsen.tagged_words_at_iff_returns_at}.

\subsection{Insufficiency of a return test}

The tagged equations accept any strict return to the prescribed final
profile. The starting lengths determine which moves are possible, and
different starting profiles at the same order can follow different laps.
Lin and Majumdar call a counter system \emph{flat} when each control state
lies on at most one simple cycle~\cite[\S~2]{LinMajumdar2021}. Already in
\autoref{fig:scale-two-loops}, one order has two simple loops. Choose the lap
that takes the right loop and then the left loop. To reverse the lap, undo
the left loop first and then the right loop. Repeating this from \(t=(1,1)\)
gives the profiles
\((1,1), (2,3), (5,8), \ldots\), with coordinate sums \(2,5,13,\ldots\).
A test for a return to \(t\) accepts the seed by the empty return. It also
accepts \((2,1)\), since subtracting the second length from the first gives
\(t\) in one move. The accepted sums include \(2\) and \(3\), so they fail
the doubling condition on \(U\).

\begin{figure}[htbp]
  \centering
  \begin{tikzpicture}[ >=Stealth, order/.style={draw, rounded corners=2pt, inner
      sep=3.5pt, font=\small\ttfamily}, move/.style={font=\small\ttfamily}, ]
      \node[order, thick] (p0) at (0,0) {AABC=CDDB}; \node[order] (p8) at
      (3.3,0) {ABAC=CDDB}; \node[order] (p7) at (6.6,0) {ABCAC=DDB};
      \node[order] (p6) at (9.9,0) {BCAC=DADB}; \node[order] (p5) at (9.9,-1.35)
      {BCAC=ADDB}; \node[order] (p4) at (9.9,-2.7) {CBAC=ADDB}; \node[order]
      (p3) at (6.6,-2.7) {CBAAC=DDB}; \node[order] (p2) at (3.3,-2.7)
      {BAAC=DCDB}; \node[order] (p1) at (0,-2.7) {BAAC=CDDB}; \draw[->] (p0) --
      node[move, above] {CA} (p8); \draw[->] (p8) -- node[move, above] {AC}
      (p7); \draw[->] (p7) -- node[move, above] {DA} (p6); \draw[->] (p6) --
      node[move, right] {BD} (p5); \draw[->] (p5) -- node[move, right] {AB}
      (p4); \draw[->] (p4) -- node[move, below] {CA} (p3); \draw[->] (p3) --
      node[move, below] {DC} (p2); \draw[->] (p2) -- node[move, below] {BD}
      (p1); \draw[->] (p1) -- node[move, left] {CB} (p0); \draw[->, dashed,
      RoyalBlue] (p8) -- node[move, above left] {CA} (p1);
  \end{tikzpicture}
  \caption{Part of the strict order graph at \(\texttt{AABC=CDDB}\). Each arrow
    shows a forward move and names the winner followed by the donor. The solid
    arrows show the chosen lap, and the dashed arrow gives an alternate shorter
    route back.}
  \label{fig:scale-four-lap}
\end{figure}
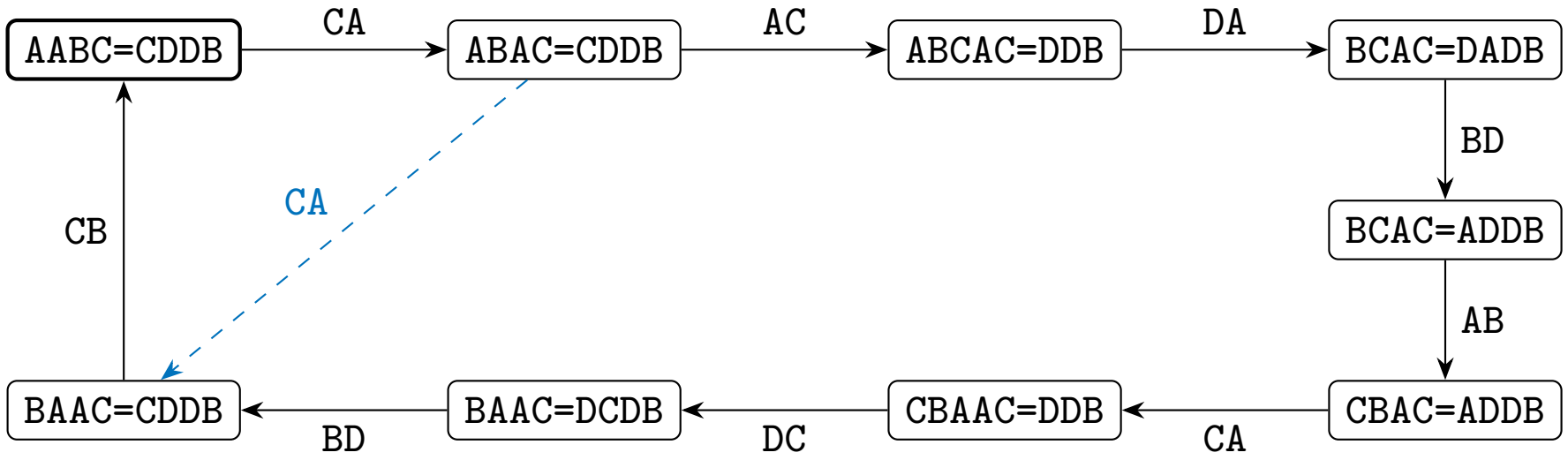

\autoref{fig:scale-four-lap} shows the same issue for the order used below. The
nine-edge walk is the chosen lap at \(\mathcal P = \texttt{AABC=CDDB}\). In
coordinate order \(A,B,C,D\), start at \(x_* = (1,1,4,1)\). The forced moves are
\(CA,CA,CB\), with the second move taking the dashed edge. Each subtracts one
from the \(C\) length, taking it from \(4\) to \(1\) while the other lengths
stay at \(1\). This returns to \(t = (1,1,1,1)\). The accepted sums include
\(4\) (from \(t\)) and \(7\) (from \(x_*\)), failing the doubling condition.

Thus, we need to keep the profiles generated by reversing the chosen lap and
exclude extra profiles such as \(x_*\) which take alternate loops back to the
chosen order.

\subsection{Isolating returns on one orbit}

Fix an order \(\mathcal P\), a chosen lap with reverse action \(M\), and a
positive integer seed \(t\). The primary test asks whether \(x\) returns to
\(t\) at \(\mathcal P\). A \emph{companion test} for a matrix \(Q\) instead
asks whether \(Qx\) returns to \(Qt\) at the same order. If \(Qt\) is a
positive integer profile and \(QM = MQ\), then
\begin{gather*}
  Q M^j t = M^j Qt \qquad (j \in \Nat).
\end{gather*}
Thus \(QM^jt\) follows the chosen lap (\(M^{-1}\)) forward \(j\) times to
\(Qt\), and every profile on the chosen orbit passes the companion test.

\paragraph*{An example with two loops}
In \autoref{fig:scale-two-loops}, choose two laps. The first takes the right
loop and then the left loop. The second takes just the left loop. Let \(M_1\)
and \(M_2\) be their respective reverse actions. In coordinate order
\((x_A,x_B)\), these reverse actions are
\begin{gather*}
  M_1 = \begin{pmatrix}1 & 1\\ 1 & 2\end{pmatrix},
  \qquad
  M_2 = \begin{pmatrix}1 & 1\\ 0 & 1\end{pmatrix}.
\end{gather*}
Take \(Q = M_1\) and \(t = (1,1)^\top\), so the new target is \(Qt =
(2,3)^\top\). For \(j \geq 1\), the profile \(M_2^jt = (j + 1,1)^\top\) is
mapped by \(Q\) to \((j + 2,j + 3)^\top\). Its first move takes the right loop,
giving \((j+2,1)^\top\). No coordinate can increase during a strict return. The
second coordinate therefore never reaches the required \(3\) in \(Qt\). The test
keeps the chosen orbit and rejects every profile \(M_2^jt\) with \(j \geq 1\).

Applying the two reverse actions in succession can still give a profile
that passes both tests. Take \(x = M_2M_1t\) in the same example. Its
primary and companion returns are
\begin{gather*}
  x = (5,3) \xrightarrow{\text{left}} (2,3)
    \xrightarrow{\text{right}} (2,1) \xrightarrow{\text{left}} (1,1),\\
  Qx = (8,11) \xrightarrow{\text{right}} (8,3)
    \xrightarrow{\text{left}} (5,3) \xrightarrow{\text{left}} (2,3).
\end{gather*}
The first return reaches \(t\) and the second reaches \(Qt\). The total
\(S(x)=8\) is still an extra accepted total between \(5\) and \(13\), violating
the doubling criterion.

\paragraph*{A family of companion tests}
We can require several tests at once, each preserving the chosen orbit.
For the rest of the construction, take \(t = (1,\ldots,1)^\top\) on the
\(k\) labels of \(\mathcal P\). Let \(\mathcal Q\) be a finite set of
nonnegative integer matrices that commute with \(M\) and have no zero row.
The row condition ensures that \(Qx\) is positive for every positive
profile \(x\). Include \(I\) to keep the primary test. We call these the
\emph{linked tests} and say that \(x\) is \emph{accepted} if
\begin{gather*}
  \mathsf{R}_{\mathcal P}(Qx,Qt)
  \qquad\text{for every }Q \in \mathcal Q.
\end{gather*}
Every profile \(M^jt\) passes all the tests by commutation. It remains to
find a family that rejects every extra profile.

\paragraph*{Peeling a lap}
Call a positive integer profile \(x\) \emph{peelable} if the chosen forward
lap can be taken from \(x\) with all its strict guards satisfied. In that
case it ends at the positive profile \(z = M^{-1}x\). Conversely, if
\(M^{-1}x\) is positive, reversing the lap from that profile restores
every forward guard. Thus positivity of \(M^{-1}x\) is equivalent to
peelability. We call the step from \(x\) to \(M^{-1}x\) \emph{peeling a lap}.

For the four-label example, \(x_*\) returns to \(t\) in three moves and is
unpeelable for the chosen nine-step lap. After the first \(CA\) move, the
lengths of \(A\) and \(C\) are \(1\) and \(3\), so the next edge of the chosen
lap, labelled \(AC\), fails its guard. To isolate the chosen orbit, it
suffices to rule out accepted unpeelable profiles other than the seed.

\begin{lemma}\label{lem:scale-exact-orbit}
Consider the nonempty lap at \(\mathcal P\) with reverse action \(M\), the
all-ones seed \(t\), and a family \(\mathcal Q\) as above. The linked tests
accept exactly \(\{M^jt : j \in \Nat\}\) if and only if \(t\) is their only
accepted unpeelable profile.
\end{lemma}

\begin{proof}
Suppose the tests accept exactly the orbit. The seed \(t\) passes every test
by taking the empty return from \(Qt\) to itself. If \(t\) were peelable, a
full forward lap would take it to a positive integer profile with sum less
than \(k = S(t)\). Every positive integer profile on \(k\) labels has sum at
least \(k\), so \(t\) is unpeelable. For \(j \geq 1\), we have
\(M^{-1}(M^jt) = M^{j-1}t\), which is positive because it was obtained from
\(t\) by additions. Thus every other accepted profile is peelable.

\emph{Peeling preserves acceptance.}
Let \(x\) be accepted and peelable, and put \(z = M^{-1}x\).
Since \(z\) has positive integer entries and \(t\) has all entries equal to
one, we have \(z \geq t\) coordinatewise. For a test matrix \(Q\) we obtain
\begin{gather*}
  Qz \geq Qt > 0,\qquad Qx = QMz = MQz.
\end{gather*}
So the chosen lap can be taken forward from \(Qx\) to \(Qz\).
By determinism, the accepting return from \(Qx\) to \(Qt\) agrees with that
lap for as long as both paths run. Before the end of the lap, the sum is
strictly greater than \(S(Qz) \geq S(Qt)\). The accepting return therefore
contains the entire lap. Its remaining moves, possibly none, give a return
from \(Qz\) to \(Qt\). This holds for every \(Q \in \mathcal Q\), so \(z\)
is accepted.

Now suppose \(t\) is the only accepted unpeelable profile. Starting at any
accepted \(x\), peel as long as possible. Each peel preserves acceptance
and strictly decreases the positive integer sum. The process ends at an
accepted unpeelable profile, hence at \(t\). Undoing the peels gives
\(x = M^jt\), where \(j\) is the number of peels. Every profile on that
orbit is accepted by commutation as before.
\end{proof}

A \emph{Nielsen witness} on \(k\) labels is a triple
\((\mathcal P,M,\mathcal Q)\). Here \(\mathcal P\) is an order on \(k\)
labels and \(M\) is the reverse length matrix of a nonempty lap based at
\(\mathcal P\). The finite family \(\mathcal Q\) contains \(I\), and each
matrix in it has nonnegative integer entries, has no zero row, and
commutes with \(M\). For the all-ones seed \(t=(1,\ldots,1)^\top\), we
require that \(t\) is the only accepted unpeelable profile and that
\begin{gather*}
  S(M^{j+1}t)\geq 2S(M^jt) \qquad (j\in\Nat).
\end{gather*}

The formalization packages these conditions in a structure
\nolinkurl{NielsenWitness}. The two orbit inclusions of
\autoref{lem:scale-exact-orbit} are formalized as
\nolinkurl{NielsenWitness.{orbit\_linked, orbit\_of\_linked}}.

\subsection{A certified four-label witness}
\label{subsec:four-label-witness}

The existence of an order, a lap, and a family of companion matrices satisfying
the acceptance criteria is not obvious. We search for witnesses by enumerating
orders, constructing their Nielsen graphs, and testing families of companion
matrices in increasing order of size. For four labels (\(k=4\)), the search
finds two witnesses in under five seconds. We show one here and discuss the
search and certification in \autoref{sec:search}.

Take \(\mathcal P = \texttt{AABC=CDDB}\) and the nine-move lap shown by the
solid arrows in \autoref{fig:scale-four-lap}. Its reverse action in
coordinate order \(A,B,C,D\) is
\begin{gather*}
  M =
  \begin{pmatrix}
    2 & 2 & 1 & 1\\
    0 & 2 & 1 & 2\\
    3 & 3 & 2 & 1\\
    1 & 2 & 1 & 2
  \end{pmatrix}.
\end{gather*}
Its column sums are at least two, which gives the required doubling of
the orbit totals. Take \(\mathcal Q = \{I,M - I,M + I\}\).
All three matrices commute with \(M\), have nonnegative entries, and have
no zero row. For the extra profile \(x_*\) above, the test with \(Q=M-I\)
starts at \(Qx_* = (8,7,11,8)\) and seeks \(Qt = (5,4,8,5)\), of total \(22\).
The forced moves \(CA,AC,DA\) give the totals \(26,23,18\). Once the total
drops below \(22\), the path can no longer reach the target.

To apply \autoref{lem:scale-exact-orbit}, we must show that \(t\) is the only
unpeelable profile that passes all the tests. We check this in two steps.

\paragraph*{Bounding the total}
A test fails if its forward path stops or reaches an order from which
\(\mathcal P\) is unreachable while the total is still above the target
total. Since totals decrease, the path cannot have reached the target
earlier.

For example, suppose \(x_A\geq x_C\) in the primary test. At equality
the path stops. If \(x_A>x_C\), the move \(AC\) reaches
\(\texttt{ACABC=DDB}\), from which there is no path back to \(\mathcal P\).
The remaining total \(S(x)-x_C\) is at least \(S(x)/2\) because
\(x_A\geq x_C\). So whenever \(S(x)>8\), either outcome rules out a return
to \(t\), whose total is \(4\).

The certificate applies the same argument to \(36\) regions covering
the relative lengths \(x/S(x)\) of unpeelable profiles that pass the
primary test. In each region it picks a test \(Q\) and verifies that
the path from \(Qx\) stops or leaves the orders that can reach
\(\mathcal P\) with at least \(mS(x)\) total length remaining, for some
fixed \(m>0\) for that region. Thus the test rejects whenever
\(S(x)>S(Qt)/m\). The largest of these thresholds is \(132\), so every
accepted unpeelable profile has \(S(x)\leq132\).

\paragraph*{Checking the remaining profiles}
Start at \((\mathcal P,t)\) and enumerate paths backwards along incoming edges
while the total is at most \(132\). For a primary return from \(x\) to \(t\),
the total increases along the reversed path until it reaches \(S(x)\). Thus the
search visits every such starting profile with \(S(x)\leq 132\). The enumeration
gives \(663\) unpeelable starting profiles at \(\mathcal P\). The companion
tests rule out every profile except \(t\).

This certifies \((\mathcal P,M,\mathcal Q)\) as a Nielsen witness.
By \autoref{lem:scale-exact-orbit}, the linked tests accept exactly the
chosen orbit.

The formalization packages this witness as \nolinkurl{fourLabelWitness} and
uses it as the default inhabitant of \nolinkurl{NielsenWitness}.

\subsection{Constructing a scale from an orbit}
\label{subsec:scale-orbit}

Fix a Nielsen witness \((\mathcal P,M,\mathcal Q)\) on \(k\) labels (such as in
\autoref{subsec:four-label-witness}). By \autoref{lem:scale-exact-orbit}, its
linked tests accept exactly the orbit from the all-ones seed \(t\). Choose the
tag padding \(K = 3k+2\) and define
\begin{gather*}
  u_j = K S(M^jt),\qquad U = \{u_j : j \in \Nat\}.
\end{gather*}
The doubling condition of the witness gives \(u_{j+1}\geq 2u_j\) for
every \(j\). Thus \(U\) is unbounded and satisfies the required gap
condition.

\paragraph*{Encoding the scale}
Let \(G,N\) be the input variables with lengths \(g,n\). Use auxiliary
words \(V_0,\ldots,V_{k-1}\) with lengths \(\ell_i = \len{V_i}\), and require
\begin{gather}
  \len{V_0 \cdots V_{k-1}} = \len{N}. \label{eqn:vn-len-eq}
\end{gather}
This sets \(S(\ell) = n\). For each \(Q \in \mathcal Q\), take a copy of the
conjunction from \autoref{lem:scale-tagged-return} with \(r = Qt\).
Its scale input is \(G\). For each profile input \(H_i\), substitute the
concatenation term
\begin{gather*}
  V_0^{Q_{i0}} \cdots V_{k-1}^{Q_{i,k-1}}.
\end{gather*}
The exponents are fixed nonnegative integers, with zero copies contributing the
empty word. This term has length \((Q\ell)_i\). The copy therefore tests for a
strict return from \(Q\ell\) to \(Kg\,Qt\) at \(\mathcal P\) and enforces \(g >
0\). Each copy uses fresh auxiliaries. Let \(\Psi(G,N,\bar Z)\) be the
conjunction of these tests and the sum equality (\ref{eqn:vn-len-eq}).

It remains to prove \eqref{eqn:scale-equiv} for \(\Psi\).

\paragraph*{From word solutions to scale membership}
Take a solution of \(\Psi\), and set \(h=Kg\), which is positive by the primary
test. In the return for any \(Q\), the terminal lengths \(hQt\) are multiples of
\(h\). Reading the path backwards only adds lengths, so the lengths at every
state, including the start, are multiples of \(h\). In particular, the test with
\(Q=I\) gives \(\ell = hx\) for a positive integer profile \(x\).

Divide every profile along the return from \(Q\ell=hQx\) to \(hQt\) by \(h\). This
preserves strict comparisons and subtractions, so the same path takes \(Qx\) to
\(Qt\). Thus \(x\) passes all the linked tests, and
\autoref{lem:scale-exact-orbit} gives \(x = M^jt\) for some \(j\). The sum
constraint now gives
\begin{gather*}
  n = S(\ell) = h S(M^jt) = g u_j .
\end{gather*}
Hence, \(\scaleU(g,n)\) holds.

\paragraph*{From scale membership to word solutions}
Suppose \(\scaleU(g,n)\) holds. Then \(g>0\) and \(n=gu_j\) for some \(j\). Put
\(h = Kg\) and \(\ell = hM^jt\). Choose \(V_i = 0^{\ell_i}\). Their lengths sum
to \(n\). For each \(Q\), the linked tests give a return from \(QM^jt\) to
\(Qt\). Multiply its lengths by \(h\) to obtain a return from \(Q\ell\) to
\(hQt\). The tagged-return lemma supplies assignments for the auxiliary words
for this test with the given word for \(G\). Since the test auxiliaries are
fresh, the choices combine into one solution of \(\Psi\).
This proves the required equivalence (\ref{eqn:scale-equiv}) for every fixed
assignment to \(G,N\).

The gap condition and the formula equivalence are formalized in Lean as
\texttt{NielsenWitness.\{orbit\_sparse, scaled\_formula\_correct\}}.

\section{Reduction to word equations with length constraints}
\label{sec:reduction}
To complete the reduction, we translate \EPADScale{U} instances to binary
word equations and length equalities. Each arithmetic variable is represented
by a word length.

\begin{theorem}\label{thm:reduction-epad-words} Fix \(U\subseteq\NatPos\).
  Suppose a fixed conjunction \(\Psi(G,N,\bar Z)\) of binary word equations and
  length equalities satisfies, for every pair of binary words \(w,v\),
  \begin{gather*}
    \scaleU(\len{w},\len{v})\text{ holds}
    \quad\Longleftrightarrow\quad
    \exists\rho\ \bigl(\rho(G)=w\land\rho(N)=v\land\rho\models\Psi\bigr).
  \end{gather*}
  Then there is a computable satisfiability-preserving reduction from positive
  conjunctive \EPADScale{U} instances with positive divisors to finite
  conjunctions of binary word equations and length equalities.
\end{theorem}

\begin{proof}
We define a term map \(L\mapsto\widehat L\) and an atom map
\(\alpha\mapsto\tau(\alpha)\). Introduce a distinct word variable \(X_i\) for
each arithmetic variable \(x_i\). For any \(L=c+\sum_{i=1}^m a_i x_i\), set
\begin{gather*}
  \widehat L = 0^c X_1^{a_1}\cdots X_m^{a_m}.
\end{gather*}
The superscripts count copies in the concatenation, with zero copies giving the
empty word. Fix arbitrary words \(w_i\) for the \(X_i\), and set
\(\nu(x_i)=\len{w_i}\). Under this assignment, \(\widehat L\) has length
\(\nu(L)\). This definition is complete, as all source terms are additive.

The atom map sends each input atom \(\alpha\) to a conjunction \(\tau(\alpha)\)
of word equations and length equalities, with local auxiliary variables where
needed. We treat the conjunction \(0<L\land L\mid R\) as a single guarded
atom, written \(L\mid R\) below. For each case, we show that the assignment
of the words \(w_i\) extends to a solution of \(\tau(\alpha)\) if and only if
\(\nu\models\alpha\).

For an equality or a nonstrict inequality, define \(\tau\) as follows, with
a slack word \(E\) local to the inequality.
\begin{gather*}
  \tau(L=R) = \bigl(\len{\widehat L} = \len{\widehat R}\bigr),\qquad
  \tau(L\leq R) = \bigl(\len{\widehat L E} = \len{\widehat R}\bigr).
\end{gather*}
The first equation holds exactly when \(\nu(L)=\nu(R)\). The second admits a
slack word exactly when \(\nu(L)\leq\nu(R)\), since the slack length is the
difference. To translate \(L<R\), expand it to \(L+1\leq R\), which adds a
letter \(0\) to the left term. Reverse inequalities use the same rules with
the arguments exchanged.

For \(L\mid R\) with its positive-divisor guard, we build a primitive word
of length \(\nu(L)\) and require a word of length \(\nu(R)\) to commute with
it, as in the length-divisibility construction of Barros, Cadilhac, and
P\'erez~\cite[Appendix~A]{BarrosCadilhacPerez2026}. With local variables
\(Z,Y\), define
\begin{gather*}
  \tau(L\mid R) =
  (Z0=0Z)\land\bigl(\len{Z1}=\len{\widehat L}\bigr)\land
  (YZ1=Z1Y)\land\bigl(\len{Y}=\len{\widehat R}\bigr).
\end{gather*}
Write \(d=\nu(L)\) and \(e=\nu(R)\). The equality \(\len{Z1}=d\) enforces
the guard \(d>0\) and sets the length of \(Z\) to \(d-1\). By the commutation
theorem~\cite{DayEtAl2018}, \(Z0=0Z\) forces \(Z\) to be a power of
\(0\). Thus \(Z1\) evaluates to \(0^{d-1}1\), which is primitive because it
contains exactly one \(1\). By the same theorem, \(YZ1=Z1Y\) forces \(Y\)
to be a power of that block, including the zeroth power \(\varepsilon\). The
equality \(\len{Y}=e\) therefore gives \(d\mid e\). Conversely, for \(d>0\)
and \(e=qd\), assigning \(0^{d-1}\) to \(Z\) and \((0^{d-1}1)^q\) to
\(Y\) satisfies all four constraints.

For a scale atom, define
\(\tau(\scaleU(L,R))=\Psi(\widehat L,\widehat R,\bar Z')\) by substituting
\(\widehat L,\widehat R\) for \(G,N\) and using fresh local names \(\bar Z'\).
The substituted terms have lengths \(\nu(L),\nu(R)\), so the hypothesis on
\(\Psi\) gives the equivalence for this atom.

Translate each input conjunct using \(\tau\). Every occurrence of \(x_i\) uses
the same word variable \(X_i\), and each translated conjunct gets its own fresh
auxiliary variables. Conjoin the resulting constraints and quantify all their
variables existentially. The construction is computable because the translation
rules use finite repetitions and copies of fixed constraints.

From a word solution, take the lengths of the words assigned to the \(X_i\). By
the equivalence for each atom, these lengths satisfy the arithmetic instance.
Conversely, given an arithmetic solution \(\nu\), assign \(0^{\nu(x_i)}\) to
each \(X_i\). The same equivalence supplies witnesses for the auxiliary
variables of each conjunct. These witnesses can be chosen independently and
combined into a solution of the whole conjunction.
\end{proof}

In the Lean formalization, \nolinkurl{EPADS.Instance.toWords_correct} proves the
satisfiability equivalence for the translated word formula given a correct scale
encoding, enforced by \nolinkurl{ScaledCorrect}.

\begin{theorem}\label{thm:reduction-undecidability} Satisfiability of finite
  conjunctions of binary word equations and length equalities is undecidable.
\end{theorem}

\begin{proof}
Take \(U=\{K S(M^jt):j\in\Nat\}\) from \autoref{subsec:scale-orbit}. This
set is unbounded and satisfies the doubling condition, and its scale predicate
has a word definition \(\Psi\) as required by \autoref{thm:reduction-epad-words}.

Given \(P\in\Int[x_1,\ldots,x_n]\), translate \(P=0\) over the integers to
\(P_+=P_-\) over the naturals as in \autoref{subsec:prelim-diophantine}.
Apply \autoref{thm:epad-scale} to obtain an \EPADScale{U} instance \(\Phi_P\).
Apply \autoref{thm:reduction-epad-words} to \(\Phi_P\) and output the resulting
conjunction \(F_P\) of binary word equations and length equalities. The three
translations give the equivalences
\begin{gather*}
  \begin{aligned}
    &\text{\(P=0\) has an integer solution} \\
    &\quad\Longleftrightarrow\quad
      \text{\(P_+=P_-\) has a natural-number solution} \\
    &\quad\Longleftrightarrow\quad \text{\(\Phi_P\) is satisfiable} \\
    &\quad\Longleftrightarrow\quad \text{\(F_P\) is satisfiable}.
  \end{aligned}
\end{gather*}
Each translation is computable, so a decision procedure for these word
constraints would decide Diophantine satisfiability.
\end{proof}

Lean's \nolinkurl{reduce_integers_to_conjunction_correct} proves that the
output conjunction is satisfiable exactly when the input integer polynomial
has a zero.

\begin{corollary}\label{cor:single-word-equation}
  Over \(\{0,1\}\), satisfiability of a single word equation together with
  a finite conjunction of length equalities is undecidable.
\end{corollary}

\begin{proof}
Given a conjunction of word equations and length equalities, list its word
equations as \(L_i=R_i\) for \(1\leq i\leq m\). Keep all the original length
equalities. Replace the word equations by one concatenated equation and add a
length equality for each pair of blocks.
\begin{gather*}
  L_1\cdots L_m = R_1\cdots R_m,\qquad
  \len{L_i} = \len{R_i}\quad (1\leq i\leq m).
\end{gather*}
An empty concatenation is \(\varepsilon\). Every solution of the original
conjunction satisfies the new constraints. Conversely, if \(m>0\), the
values of \(L_1\) and \(R_1\) are prefixes of the same word, and
\(\len{L_1}=\len{R_1}\) makes those prefixes equal. Cancel the common prefix
and repeat to recover \(L_i=R_i\) for every \(i\).

This gives a computable reduction from the problem in
\autoref{thm:reduction-undecidability} to the single-equation case.
\end{proof}

Lean's \nolinkurl{Conjunction.toSingleEquation_sat} proves satisfiability
preservation. \nolinkurl{Conjunction.toSingleEquation_shape} verifies the
output form.

\section{Worked Examples}
We work through the reduction on two Diophantine equations over \(\Nat\).
For the satisfiable equation \(xy=6\), we show how an initial solution
extends to solutions of the \EPADScale{U} instance and the word constraints.
For the unsatisfiable equation \(x^2+y^2+1=0\), we show how the translated
constraints yield a contradiction.

\subsection{A satisfying assignment for \texorpdfstring{\(xy=6\)}{xy = 6}}

Give the product a name \(z\) and require \(z=6\). Keeping the literal constant
in this equality, the arithmetic reduction gives the following conjunction,
where each divisibility atom requires a positive divisor.
\begin{gather*}
  x,y,z<B,\qquad z=6,\\
  B\geq 2,\qquad B\mid D,\qquad B+1\mid D,\\
  \scaleU(D,H),\qquad \scaleU(D+1,H+B),\\
  p_y<H,\qquad D\mid p_y,\qquad D+1\mid p_y+y,\qquad
  D+x\mid p_y+z.
\end{gather*}
The four-label witness of \autoref{subsec:four-label-witness} has \(K=14\)
and \(t=(1,1,1,1)^\top\), giving the first scale value \(u_0=K S(t)=56\).
Choose \(B=u_0\) so that the solution \(x=2,\ y=3,\ z=6\) extends to
\begin{gather*}
  B=56,\qquad D=56\cdot57=3192,\qquad
  H=56D=178752,\qquad p_y=3D=9576.
\end{gather*}
In particular, \(H+B=56(D+1)\), so both scale atoms use \(u_0=56\) as expected.
The product test (\(D+x \mid p_y + z\)) reads \(3194\mid9582\), with quotient
\(3\).

To extend this arithmetic assignment \(\nu\) to a word solution, set
\(X_v=0^{\nu(v)}\) for each arithmetic variable \(v\). For example, \(z=6\) becomes
\(\len{X_z}=\len{0^6}\), and \(x<B\) becomes
\(\len{0X_xE_x}=\len{X_B}\), which is satisfied by \(E_x=0^{53}\).
For each inequality choose its slack word in the same way, using the
difference between the lengths of the two sides after converting a
strict inequality to a nonstrict one.

For a divisibility atom whose divisor has value \(d\) and whose quotient
is \(q\), use the local words \(Z=0^{d-1}\) and \(Y=(0^{d-1}1)^q\) from
\autoref{thm:reduction-epad-words}. The quotients for \(B\mid D\) and
\(B+1\mid D\) are \(57\) and \(56\), respectively. The three divisibilities
involving \(p_y\) each have quotient \(3\). The product test becomes
\begin{gather*}
  Z0=0Z,\qquad \len{Z1}=\len{X_D X_x},\qquad
  YZ1=Z1Y,\qquad \len{Y}=\len{X_{p_y}X_z}.
\end{gather*}
Here \(Z=0^{3193}\) and \(Y=(0^{3193}1)^3\), so \(Y\) has length \(9582\)
and commutes with \(Z1\).

The two scale atoms translate to \(\Psi(X_D,X_H,\bar Z_1)\) and
\(\Psi(0X_D,X_HX_B,\bar Z_2)\), with separate auxiliaries. Their input lengths
are \(g,56g\), with \(g=3192\) and \(g=3193\), respectively. In each copy,
assign \(V_i=0^{Kg}=0^{14g}\) for all four labels. Their lengths sum to \(56g\).
Because the total \(56\) is generated by the seed \(t\) itself, the test for
each \(Q\in\mathcal Q\) starts and ends at \(14g\,Qt\), so the return takes zero
moves. In each tagged test of \autoref{lem:scale-tagged-return}, use \(r=Qt\)
and set \(Z=0^g\), \(J=1^g\), \(E=0^{g-1}\), and \(P=\varepsilon\). Assign the
terminal word \(T_i\) to the test's local starting word \(X_i\). Assign the
prefix of \(T_i\) before its suffix tag to \(Y_i\). The row equalities then have
identical sides. These assignments satisfy the entire translated conjunction and
its single-equation form from \autoref{cor:single-word-equation}.

\subsection{A contradiction for
  \texorpdfstring{\(x^2+y^2+1=0\)}{x\string^2 + y\string^2 + 1 = 0}}

Name the products \(a=x^2\), \(b=y^2\), and introduce \(s=a+b\) and
\(z=s+1\). The arithmetic instance uses the shared constraints on
\(B,D,H\) from \autoref{sec:epad-bound}. It requires
\(x,y,a,b,s,z<B\), keeps \(s=a+b,\ z=s+1,\ z=0\), and replaces
the two products by
\begin{gather*}
  p_x<H,\qquad D\mid p_x,\qquad D+1\mid p_x+x,\qquad D+x\mid p_x+a,\\
  p_y<H,\qquad D\mid p_y,\qquad D+1\mid p_y+y,\qquad D+y\mid p_y+b.
\end{gather*}
The translated linear equalities already give a contradiction. They require
\begin{gather*}
  \len{X_s}=\len{X_aX_b},\qquad
  \len{X_z}=\len{0X_s},\qquad
  \len{X_z}=\len{\varepsilon}.
\end{gather*}
Together they force \(0=1+\len{X_a}+\len{X_b}\), which is impossible.

\section{Conclusion}
A single word equation over \(\{0,1\}\), together with a conjunction of
length equalities, suffices to encode whether an integer polynomial has a
zero. The proof uses word equations and length equalities to express a form
of divisibility in which the quotient belongs to a fixed unbounded set whose
successive elements at least double. Two uses of this relation provide a
common bound below which ordinary divisibility can express all the products
in the polynomial.

The construction also suggests a question about variable occurrences. The
Nielsen graph used in the proof arises from a quadratic word equation. Encoding
returns in this graph introduces further occurrences of the same variables. As
such, however, it remains open whether satisfiability is decidable for a single
quadratic word equation with a conjunction of length equalities.

\bibliographystyle{splncs04}
\bibliography{references}

\appendix
\section{Searching for order witnesses}
\label{sec:search}
\autoref{lem:scale-exact-orbit} reduces the search for an exact orbit to
finding an order, a lap, and companion tests for which the seed \(t\) is the
only accepted unpeelable profile. A single extra unpeelable profile refutes a
candidate. To certify a candidate finitely, we first bound the total length of
any such profile, then check the returns up to that bound for violations.

\subsection{Enumerating orders, laps, and companions}

Fix the number of labels \(k\). To enumerate orders, we list words of length
\(2k\) in which each label occurs twice, naming labels in order of first
appearance. Then we split each word into two nonempty rows and retain the
pairs with distinct heads. Finally, we retain one representative per order up to
renaming and row exchange.

For each base order \(\mathcal P\), enumerate simple loops in its order graph.
A loop is simple if it visits no order twice before returning to
\(\mathcal P\). To consider laps that revisit orders, one can also enumerate
closed walks up to a chosen length.

We compute a candidate matrix \(M\) for each loop by taking its edges in
reverse order and undoing each subtraction on a symbolic terminal profile.
We check that the reverse action at least doubles the total on the
nonnegative profiles used by the search. In the full length coordinates,
this means each column of \(M\) must sum to at least two.

The rest of the search has two parameters. The family size \(|\mathcal Q|\)
counts the test matrices, and the \emph{entry bound} \(H\) limits their positive
entries. This lets us search in bounded rounds and increase both parameters
until the search times out or finds a witness.

For a candidate \(M\) and an entry bound \(H\), solve \(QM = MQ\) as a
homogeneous linear system in the entries of \(Q\). We retain candidate
companions whose entries have greatest common divisor one, since dividing out a
common factor scales both endpoints of a test and preserves its return
condition.

Try the identity test first, then add companions from this pool up to the chosen
limit on the number of tests. If the preliminary bounded search finds an
unpeelable profile \(x \ne t\) that passes every test in the current family,
that family alone fails to isolate the orbit. An extension can succeed only if
it adds a test that rejects \(x\). For each such profile, we record which
companions reject it, and prune a branch only when its remaining choices cannot
meet one of these requirements.

To certify a family which passes preliminary tests, we still need a bound on the
total of every accepted unpeelable profile.

\subsection{Bounding the totals by an escape cover}

The one-move example in \autoref{subsec:four-label-witness} rules out
all sufficiently large profiles in a region by bounding the fraction
of the starting total left after an escape. To automate this check, we
follow incoming edges backwards from \(\mathcal P\) to find the set
\(\mathcal C\) of orders that can reach \(\mathcal P\). A walk out of \(\mathcal C\)
is a candidate for ruling out a region.

Write \(x = su\), where \(s = S(x)\) is the total and \(u\) is the normalized
profile. For unpeelable \(x\), we have \(u \geq 0\), \(S(u) = 1\), and at least
one nonpositive coordinate of \(M^{-1}u\). Each move preserves the difference
between the two row lengths, denoted \(d_{\mathcal P}\) at the base order.
If \(x\) returns to \(t\), then
\(d_{\mathcal P}(u) = d_{\mathcal P}(t)/s\). To check totals above an integer
\(B_0 \geq S(t)\), it therefore suffices to keep directions with
\(d_{\mathcal P}(u)\) between \(0\) and \(d_{\mathcal P}(t)/(B_0+1)\).
This gives one polytope for each choice of nonpositive coordinate of \(M^{-1}u\).

For a region \(R\), choose a test \(Q_R\) and a proposed forward walk out
of \(\mathcal C\). Starting from \(Q_Ru\), check that the designated
winner is at least as long as the donor at each step and that the exit
total has a positive lower bound \(m_R\). The comparisons and exit
total are linear in \(u\), so it suffices to check the vertices of \(R\).
We take \(m_R\) to be the smallest exit total at those vertices.
The weak comparisons keep the counters nonnegative throughout the
proposed walk.

Starting from \(Q_Rx=sQ_Ru\) preserves the comparisons and multiplies the
proposed totals by \(s\). The strict path follows the walk until it
exits \(\mathcal C\) or stops at a tie. Every proposed step subtracts a
nonnegative length, so even if the path stops early, its total is at
least the proposed exit bound \(sm_R\). Thus if \(sm_R>S(Q_Rt)\), the
path stops or escapes before reaching its target. This test rules out
all totals above \(S(Q_Rt)/m_R\) on \(R\).

Taking the largest bound from the pieces and the initial threshold gives
\begin{gather*}
  B = \max\left(\{B_0\} \cup
    \left\{\left\lfloor \frac{S(Q_Rt)}{m_R} \right\rfloor :
      R \text{ is a piece of the cover}\right\}\right).
\end{gather*}
Every accepted unpeelable profile has total at most \(B\).

To find a cover, the search tries the tests on each region. For a given test,
each move must pass its weak comparison throughout the region. If no test
certifies the region, the search can split it where a comparison takes both
signs and try again on both halves. With an automatic cutoff, the search
starts at \(B_0 = S(t)\) and can double \(B_0\) to narrow the region when the seed
row lengths differ. With a fixed cutoff, it takes that cutoff as \(B_0\) and
requires every ratio \(S(Q_Rt)/m_R\) to be at most \(B_0\). If no cover is found
within the search limits, a candidate that passes the bounded checks remains
unresolved.

\subsection{Checking the remaining returns}

Once \(B\) is known, enumerate reverse paths from \((\mathcal P,t)\).
At each state, follow every incoming order edge and add the donor
coordinate to the winner coordinate. Keep the resulting state if its total
is at most \(B\). Each reverse move increases the total by a positive
integer, so every branch has at most \(B - S(t)\) moves. If a profile \(x\)
at \(\mathcal P\) returns to \(t\) and \(S(x)\leq B\), the reverse path from
\(t\) to \(x\) stays within the bound. The enumeration therefore visits
every such starting profile.

When the reverse search visits \((\mathcal P,x)\), the primary test already
holds. Keep the profile for companion testing only if it is unpeelable,
as determined by a nonpositive coordinate of \(M^{-1}x\). For each companion
\(Q\), follow the forward moves from \(Qx\) and check whether the path reaches
\(Qt\) at \(\mathcal P\). If only \(t\) passes, the bounded check and the
escape cover together give the
hypothesis of \autoref{lem:scale-exact-orbit}.

\subsection{Replay of the four-label witness}

For the nine-move lap at \(\texttt{AABC=CDDB}\), entry bound \(H = 3\)
gives five admissible matrices, including the identity, in the four length
coordinates. Testing all pairs of companions in this pool certifies
\(\{I,M - I,M + I\}\) as well as \(\{I,M - 2I,M - I\}\).

The Scala search found its first witness in about five seconds, trying \(H =
1,2,3\) with at most three tests. A full sweep at \(H = 3\) took about three
seconds, checked \(324\) orders, and certified two laps.




\end{document}